\documentclass[10pt,journal,letterpaper]{IEEEtran}
\usepackage{amsmath,amssymb}
\usepackage{graphicx,booktabs}
\usepackage{cite}
\usepackage[hidelinks]{hyperref}

\usepackage{etoolbox}
\patchcmd{\IEEEbiographynophoto}
  {\vskip 4\baselineskip plus 1fil minus 0\baselineskip}
  {\vskip 2pt\relax}
  {}{\PackageError{biogap}{Could not adjust biography spacing}{}}

\begin{document}

\title{Trigger-Blind Collision Identification from Routine Vehicle Telematics Using Kinematic and Post-Trip Evidence}

\author{Jongtaek Lee, Andrei L. Badescu, and X. Sheldon Lin%
\thanks{This work was financially supported by the telematics data
provider, whose identity remains confidential.
\textit{(Jongtaek Lee, Andrei L. Badescu, and X. Sheldon Lin are
co-first authors.)}
\textit{(Corresponding author: Jongtaek Lee.)}}%
\thanks{The authors are with the Department of Statistical Sciences,
University of Toronto, Toronto, ON M5G 1Z5, Canada
(e-mail: \mbox{jongtaek.lee@mail.utoronto.ca}).}%
}

\maketitle
\bstctlcite{IEEE:BSTcontrol}

\begin{abstract}
The fleet vehicles studied here retain routine Global Positioning System records across trips.
Separately, a threshold crossing in the onboard accelerometer signal, called a trigger, prompts the device to save a short high-frequency recording for collision assessment.
A review limited to these recordings misses collisions on trips with no recorded trigger, even though their trip records remain available.
We therefore propose a retrospective, \textit{trigger-blind} framework that scans each trip using speed and acceleration derived from those records.
Boosted multiple-instance learning produces local kinematic evidence scores from trip-level labels without collision-time annotations.
Maximum pooling summarizes trip-level evidence and estimates the collision time.
A ridge-logistic classifier combines kinematic evidence with subsequent vehicle activity relative to the preceding 90 days.
In 30 train--holdout splits of 4,400 trigger-selected trips, the proposed framework achieves mean sensitivity of 80.01\% and precision of 77.84\%.
The estimated collision time falls within 60 seconds of the reference trigger time for 89.8\% of collision-positive holdout trips.
In a separate claim-based dataset, 76 of 118 collisions lack recorded triggers, limiting the maximum sensitivity of a trigger-required approach to 35.6\% in this sample.
Under an 80\% training sensitivity floor, mean holdout sensitivity is 94.58\% for triggered and 71.04\% for untriggered collisions, with an overall precision of 13.17\%.
These results demonstrate broader collision assessment while highlighting the need to improve the identification of minor collisions and control false positives.
More complete collision--trip linkage and collision-time localization can support fleet safety and road-network crash analysis.
\end{abstract}


\section{Introduction}
\label{sec:introduction}

\par Fleet telematics devices routinely record Global Positioning System (GPS) position and speed throughout a trip.
For the vehicles in this study, these signals are sampled once per second and stored in compressed form for later review.
Because these GPS records are retained for every trip, they can also be used to investigate a collision that comes to light only later.

\par Accelerometer measurements are collected at a higher frequency.
When the measured acceleration magnitude exceeds a preset threshold, a short segment of these measurements is saved for collision assessment.
We call the event that initiates this recording a \textit{trigger}.
This upstream trigger detector thus selects the segments for review, and a downstream classifier assesses each selected segment for evidence of a collision.

\par When a collision occurs without a recorded trigger, the downstream classifier receives no segment to assess.
This can happen, for example, if a minor collision produces an acceleration signal below the threshold.
Therefore, we ask whether a framework can identify a collision trip from routine GPS records without being given a selected segment.
We then ask how accurately the framework can estimate when the collision occurred within the trip.

\par For telematics studies of driving behavior and collision risk, a collision missed at the trigger stage can leave the trip in which it occurred labeled as collision-negative.
Even if the collision is later reported, the vehicle and date alone may identify several possible trips.
Assessing those trips from their GPS records can help link the collision to the driving behavior observed on the correct trip.
Such linkage also matters in insurance, where telematics data are used to study driving risk and inform pricing \cite{verbelen2018unravelling,denuit2019multivariate,guillen2021nearmiss,chan2025assessing,lee2026portfolio}.

\par Once a collision has been linked to a trip, estimating when it occurred allows the same GPS record to place it on a particular road segment or at an intersection.
Across trips, these records can help transportation researchers assess which road segments and intersections may pose a higher collision risk and at what times of day.
Including collisions missed by trigger-required approaches could give a more complete picture of these patterns.
Building on network models of traffic flow \cite{ma2024network}, transportation researchers could examine whether connected road segments share periods of elevated collision risk.

\par Studies of collision detection have used accelerometer measurements both to flag possible collisions and to classify the flagged events.
Perez et al.\ applied kinematic thresholds to naturalistic driving records and reviewed the corresponding video to identify crashes and near-crashes \cite{perez2017performance}. 
Chang et al.\ designed a system to detect head-on collisions and single-vehicle crashes at high speeds.
When both vehicle speed and acceleration exceeded preset thresholds, the system sent a front-camera image for cloud-based crash assessment \cite{chang2019deepcrash}.
Taccari et al.\ combined three-axis acceleration, speed, and dashcam video to classify automatically flagged events as crashes, near-crashes, or safe driving \cite{taccari2018classification}.
In VZCrash, Bianconcini et al.\ evaluated classifiers using only accelerometer data from 16-second recordings triggered by hard braking, hard acceleration, or a horizontal shock \cite{bianconcini2026vzcrash}.

\par Other studies use previously identified events to construct training examples.
Hozhabr Pour et al.\ divided sensor records from 546 documented accidents into overlapping 2.5-second windows and used the annotated start and end times of each accident to label the windows \cite{pour2022framework}.
Yao et al.\ detect accidents in first-person video \cite{yao2019unsupervised}, and Koran et al.\ use multiple-instance learning to localize collision evidence in video \cite{koran2026collision}.

\par To assess trips without a preselected trigger/event or an annotated collision time, we return to the routine GPS speed and position records available throughout each trip.
Although these records have lower temporal resolution than high-frequency accelerometer measurements, we hypothesize that changes in vehicle movement around a collision remain discernible at 1~Hz and provide enough evidence to identify collision trips.

\par This hypothesis motivates our \textit{trigger-blind} framework for collision identification.
Its main contribution is to remove the upstream trigger requirement so that every trip with usable GPS data can be assessed.
The framework scans each trip using windows of different lengths to capture local changes in GPS-derived speed and longitudinal and lateral acceleration.

\par We use \textit{multiple-instance learning} (MIL) with boosted regression trees \cite{dietterich1997multiple,carbonneau2018multiple,chen2016xgboost} to learn a local \textit{kinematic evidence} score at each scorable second from the windows centered there, using trip-level labels without selected segments or collision-time annotations.
Maximum pooling selects the highest local score, and the time at which it occurs provides an estimate of the collision time.
Because harsh driving can also produce strong kinematic evidence, a downstream ridge-logistic classifier combines this evidence with \textit{post-trip evidence} by comparing the vehicle's subsequent activity with its usual activity over the preceding 90 days.
Using activity observed after the trip makes the assessment retrospective.
A prompt return to the vehicle's usual driving pattern after a collision-like maneuver can weigh against a collision and help reduce false alarms.

\par The remainder of the paper is organized as follows.
Section~\ref{sec:methodology} presents the proposed framework, including trigger-blind scanning and the construction of kinematic and post-trip evidence.
Section~\ref{sec:empirical-evaluation} describes the two datasets, evaluates predictive performance, and examines the challenges of identifying untriggered collisions.
Section~\ref{sec:kinematic-interpretation} examines collision-time localization and the kinematic patterns that distinguish collision-positive from collision-negative trips.
Section~\ref{sec:conclusion} concludes the paper and discusses directions for future research.

\section{Problem Formulation and Methodology}
\label{sec:methodology}

\par The XGBoost model learns kinematic evidence using data from a trip, while the downstream classifier combines this evidence with subsequent vehicle activity.

\subsection{Problem Formulation}
\label{sec:problem-formulation}

\par Consider $N$ trips indexed by $i=1,\ldots,N$.
For each trip, time is measured in seconds, so that the trip begins at $t=0$ and ends at $t=L_i$, where the trip duration $L_i\in\mathbb N$ is positive.
We use the grid
\begin{equation*}
{\mathcal G_i = \{0,1,\ldots,L_i\}.}
\end{equation*}

\par Let $\mathbf X_i(t)$ denote the kinematic vector at time $t\in\mathcal G_i$ of trip $i$:
\begin{equation*}
\mathbf X_i(t) = \left(a_i^{\mathrm{long}}(t), a_i^{\mathrm{lat}}(t), v_i(t)\right)^\top.
\end{equation*}
The three channels in $\mathbf{X}_i(t)$ are longitudinal acceleration, lateral acceleration, and speed, respectively.
These channels are constructed from GPS measurements using the reconstruction procedure described in Section~\ref{sec:study-data}.
Although each trip is represented on a one-second time grid, one or more channels may be unavailable at some time points because of the GPS compression.

\par Let $Y_i\in\{0,1\}$ be the trip-level collision label, where $Y_i=1$ denotes a collision-positive trip and $Y_i=0$ denotes a collision-negative trip.
The target probability is
\begin{equation*}
\pi_i = \Pr\!\left(Y_i=1\mid\mathbf K_i,\mathbf P_i\right),
\end{equation*}
where $\mathbf K_i$ is the vector of kinematic covariates derived from $\{\mathbf X_i(t):t\in\mathcal G_i\}$, and $\mathbf P_i$ is the vector of post-trip covariates.

\par Let $\widehat Y_i\in\{0,1\}$ denote the predicted collision label.
Sensitivity, specificity, and precision are defined as
\begin{equation*}
\begin{aligned}
\mathrm{Sensitivity} &= \Pr(\widehat Y_i=1\mid Y_i=1),\\
\mathrm{Specificity} &= \Pr(\widehat Y_i=0\mid Y_i=0),\\
\mathrm{Precision} &= \Pr(Y_i=1\mid\widehat Y_i=1).
\end{aligned}
\end{equation*}
These measure the proportion of collisions correctly identified, the proportion of non-collision trips correctly classified, and the proportion of predicted collisions that are actual collisions, respectively.

\par To formally state the trigger-blind objective, let $T_i=1$ indicate that at least one upstream trigger was recorded for trip $i$, and let $T_i=0$ indicate that no trigger was recorded.
For collision-positive trips, write $s_u=\Pr(\widehat Y_i=1\mid Y_i=1,T_i=u)$ and $p_u=\Pr(T_i=u\mid Y_i=1)$ for $u\in\{0,1\}$.
Overall sensitivity can be decomposed as
\begin{equation}
\label{eq:trigger-sensitivity}
\Pr(\widehat Y_i=1\mid Y_i=1)=s_1p_1+s_0p_0.
\end{equation}
A trigger-required framework excludes trips with $T_i=0$ before classification, effectively setting $\Pr(\widehat Y_i=1\mid Y_i=1,T_i=0)=0$.
This creates \textit{lost sensitivity}: collisions without recorded triggers cannot be identified, regardless of how accurately the downstream classifier performs on triggered trips.
Consequently, overall sensitivity is bounded above by trigger coverage, $\Pr(T_i=1\mid Y_i=1)$.
The proposed framework instead evaluates all eligible trips, regardless of $T_i$, and does not use trigger status as an input.

\subsection{Trigger-Blind Scanning}
\label{sec:trigger-blind-scanning}

\par Trigger-blind scanning examines the full time grid $\mathcal G_i$ without using the existence or location of recorded triggers.

\par Each time $t\in\mathcal G_i$ at which a local window is centered is called a \textit{candidate center}.
For a candidate center $t\in\mathcal G_i$ and a window width $w\in\mathcal W=\{5,15,30\}$ seconds, define the \textit{multiscale window} to examine the surrounding kinematic data:
\begin{equation*}
{W_i^{(w)}(t)=\{s\in\mathcal G_i:|s-t|\leq w/2\}.}
\end{equation*}
For $s\in\mathcal G_i$, let $I_i(s)=1$ if any kinematic channel is available at time $s$, and $I_i(s)=0$ otherwise.
A candidate center is \textit{scorable} when at least one of its multiscale windows contains an available kinematic value:
\[
\mathcal C_i=\{t\in\mathcal G_i:\exists w\in\mathcal W,\ \max\nolimits_{s\in W_i^{(w)}(t)} I_i(s)=1\}.
\]
Let $K_i$ denote the number of scorable centers in trip $i$, and let $c_{ik}$, $k=1,\ldots,K_i$, denote the $k$th scorable center in chronological order.
Then
\[
{\mathcal C_i=\{c_{i1},\ldots,c_{iK_i}\}\subseteq\mathcal G_i,\quad c_{i1}<\cdots<c_{iK_i}.}
\]
Only trips with $K_i\geq1$ are eligible for model fitting and evaluation.

\subsection{Kinematic Evidence}
\label{sec:kinematic-features}

\par Kinematic evidence measures how strongly speed and acceleration patterns indicate a collision.

\par For each scorable center $c_{ik}$, we construct the vector of kinematic features
\begin{equation*}
{\boldsymbol\phi_{ik}=\Phi(\mathbf X_i,c_{ik})\in\mathbb R^{108},}
\end{equation*}
where $\mathbf X_i=\{\mathbf X_i(t):t\in\mathcal G_i\}$ and $\Phi$ maps the trip and center to 108 features: 45 magnitude, 27 dynamics, 18 availability, 3 density, 12 speed-context, and 3 trip-position features.
The full definitions are given in Table S1 of the Supplementary Material.

\par Because collision labels are available only at the trip level, we use weakly supervised MIL \cite{dietterich1997multiple,carbonneau2018multiple}.
Each $\boldsymbol\phi_{ik}$ is an unlabeled instance in the bag
\begin{equation*}
\mathcal B_i = \{\boldsymbol\phi_{ik}:k=1,\ldots,K_i\}.
\end{equation*}
Only the bag has label $Y_i$; no trigger information or collision-time annotations are supplied.

\par Let $F_\theta(\boldsymbol\phi_{ik})$ be an additive ensemble of $M$ regression trees fitted with XGBoost \cite{chen2016xgboost} for a scorable center $c_{ik}$ of trip $i$:
\begin{equation*}
F_\theta(\boldsymbol\phi_{ik}) = b_0+\eta\sum_{m=1}^{M}f_m(\boldsymbol\phi_{ik}),
\end{equation*}
where $M=400$ is the number of boosting rounds, and $\eta=0.03$ is the learning rate.
The initial raw score is $b_0=\operatorname{logit}(\bar Y_{\mathrm{train}})$, where $\bar Y_{\mathrm{train}}$ is the proportion of collision-positive trips in the corresponding training sample.
Here, $f_m$ is a fitted regression tree and $\theta$ denotes the learned tree parameters.

\par For each scorable center $c_{ik}$, $k=1,\ldots,K_i$, the fitted ensemble assigns the \textit{local kinematic evidence score} $z_{ik}=F_\theta(\boldsymbol\phi_{ik})$, where larger values indicate stronger evidence of a collision.
Maximum pooling gives the strongest kinematic evidence within each trip:
\begin{equation}
\label{eq:max-pooling}
{Z_i=\max_{1\leq k\leq K_i}z_{ik},\quad k_i^\ast\in\operatorname*{arg\,max}_{1\leq k\leq K_i}z_{ik}.}
\end{equation}
Here, $Z_i$ is the \textit{pooled kinematic evidence score}, and $t_i^\ast=c_{ik_i^\ast}$ is the \textit{peak-score time}, at which the maximum is attained.
For a collision-positive trip, we use this center as the inferred \textit{collision time}.
For a collision-negative trip, it simply marks the location of the strongest kinematic evidence.
We prefer maximum pooling to normalized log-sum-exp pooling \cite{koran2026collision}, which can dilute brief, localized collision evidence as the number of scorable centers increases with trip duration.

\par The ensemble is trained with one binary negative log-likelihood per trip.
Writing $p_i^{\mathrm{kin}}=\sigma(Z_i)$, with the sigmoid function $\sigma(x)=[1+\exp(-x)]^{-1}$, the trip-level loss is
\begin{equation*}
\begin{aligned}
\ell_i(F_\theta)&=-[Y_i\log p_i^{\mathrm{kin}}+(1-Y_i)\log(1-p_i^{\mathrm{kin}})]\\
&={\log[1+\exp(Z_i)]-Y_iZ_i.}
\end{aligned}
\end{equation*}

\par Since each trip contributes one loss term to the objective function, the regularized kinematic-learning objective is
\begin{equation*}
\begin{aligned}
\mathcal L_{\mathrm{kin}}(F_\theta)&=\sum_{i=1}^{N}\ell_i(F_\theta)\\
&\quad+\sum_{m=1}^{M}\left[\gamma J_m+\frac{\lambda_X}{2}\sum_{j=1}^{J_m}\beta_{mj}^{2}+\alpha_X\sum_{j=1}^{J_m}|\beta_{mj}|\right].
\end{aligned}
\end{equation*}
The $m$th tree has $J_m$ terminal leaves, and $\beta_{mj}$ is the leaf value assigned to leaf $j$.
The tree-size penalty $\gamma\geq0$ discourages unnecessary leaves, while $\lambda_X\geq0$ and $\alpha_X\geq0$ shrink leaf scores through $L_2$ and $L_1$ penalties.
Following the idea of multiple-instance boosting \cite{viola2005multiple}, we adapt gradient tree boosting to the trip-level loss.
At each boosting round, we derive center-level gradients from the trip-level loss.
While Sikka et al. \cite{sikka2014classification} use a smooth approximation to address the non-differentiability of maximum pooling, we retain the exact maximum.
When several centers attain the same maximum score, the gradient is divided equally among them.
For tree fitting, we use a nonnegative diagonal approximation to the Hessian.
The detailed training algorithm and hyperparameter settings are provided in Section S2 of the Supplementary Material.

\par To capture the temporal context of collision-related evidence, we retain scores at offsets of 1 to 10 seconds on either side of the peak.
We compared this representation with $Z_i$ alone, several separated high-scoring peaks, and temporal concentration measures \cite{chan2026episodes}; the selected representation provided a favorable sensitivity--precision balance.

\par For a scorable time $t=c_{ik}$, define $z_i(t)=z_{ik}$. The peak-score time $t_i^\ast$ is measured in seconds.
Thus, the resulting kinematic evidence vector is
\begin{equation*}
{\mathbf K_i=\left(\begin{gathered}z_i(t_i^\ast-10),\ldots,z_i(t_i^\ast-1),Z_i,\\z_i(t_i^\ast+1),\ldots,z_i(t_i^\ast+10)\end{gathered}\right)^\top\in\mathbb R^{21}.}
\end{equation*}
If a neighboring center falls outside the trip or is unscorable, its local score is replaced by the mean score at the corresponding offset in the training data.

\subsection{Post-Trip Evidence}
\label{sec:post-trip-evidence}

\par Post-trip evidence characterizes subsequent activity and inactivity of the same vehicle relative to its historical usage.

\par Let $s_i$ and $e_i$ denote the calendar start and end times of trip $i$, expressed in seconds on a common time scale.
Let $(s_{ip}^{+},e_{ip}^{+})$, $p=1,2,\ldots$, denote the start and end times of subsequent trips for the same vehicle, with duration $L_{ip}^{+}=e_{ip}^{+}-s_{ip}^{+}$.
We define $G_i$ as the time until the next recorded trip and $G_i^{>5}$ as the time until the first recorded subsequent trip lasting more than five minutes, both measured in hours.

\par The observation cutoff for $G_i$ is set one month after the end of the latest trip in the dataset, whereas $G_i^{>5}$ uses a 48-hour follow-up window.
If no qualifying trip is observed, the corresponding gap is right-censored and recorded as the elapsed time from trip end to its observation cutoff.
We introduce binary indicators $R_i$ and $R_i^{>5}$, which equal one when the corresponding gap is right-censored and zero otherwise.

\par We also define $Q_i$ as the number of initial consecutive subsequent trips that start within 30 minutes after $e_i$ and last no more than five minutes.
Such short trips may occur when a vehicle is moved to a safer location following a collision.

\par For $h\in\mathcal H=\{6,12,24,48\}$ hours, the observed subsequent-trip count is
\begin{equation*}
{N_i(h)=\sum_{p\geq1}\mathbf{1}\{e_i<s_{ip}^{+}\leq e_i+3600h\}.}
\end{equation*}
A zero trip count indicates that no subsequent trips are recorded within the observation horizon, not necessarily that the vehicle remains inactive.
For example, telematics monitoring may have been interrupted or discontinued.
We therefore emphasize evidence of continued vehicle activity rather than interpreting the absence of recorded activity as evidence of a collision.

\par We estimate the expected number of trips $E_i(h)$ over the next $h$ hours using the same vehicle's preceding 90 days of activity.
Each week is divided into 168 hourly bins (7 days $\times$ 24 hours).
For each bin $b$, let $n_{ib}$ denote the number of historical trip starts and $w_{ib}$ the number of times that bin is observed over the 90 days.
The expected trip count is
\begin{equation*}
{E_i(h)=\sum_{b\in\mathcal U_i(h)}\frac{n_{ib}}{w_{ib}},\quad h\in\mathcal H,}
\end{equation*}
where $\mathcal U_i(h)$ contains the hourly bins corresponding to the next $h$ hours after trip $i$.

\par Then, we define the relative activity deficit as
\begin{equation*}
D_i(h) = \frac{\max\{E_i(h)-N_i(h),0\}}{1+E_i(h)}, \qquad h\in\mathcal H.
\end{equation*}
This measures how much subsequent driving falls below the vehicle's expected activity, relative to its usual usage.
If no subsequent trip is recorded during a complete 48-hour follow-up period, $N_i(h)=0$ and $D_i(h)=E_i(h)/(1+E_i(h))$ for all $h\in\mathcal H$, while $Q_i=0$.

\par Finally, the post-trip covariate vector $\mathbf P_i$ is
\[
{
\mathbf P_i=\left(\begin{gathered}
G_i,G_i^{>5},R_i,R_i^{>5},Q_i,\\
(N_i(h))_{h\in\mathcal H},\ (E_i(h))_{h\in\mathcal H},\\
(D_i(h))_{h\in\mathcal H}
\end{gathered}\right)^\top.
}
\]
The horizon-indexed entries are ordered by increasing $h$.

\subsection{Trip-Level Collision Classification}
\label{sec:trip-classification}

\par The downstream classifier combines kinematic and post-trip covariates to estimate the probability of a collision.

\par We model the trip-level collision outcome $Y_i$ using logistic regression:
\begin{equation*}
\operatorname{logit}(\pi_i) = \beta_0 + \boldsymbol\beta_K^\top\mathbf K_i + \boldsymbol\beta_P^\top\mathbf P_i.
\end{equation*}
The regression coefficients are estimated using ridge-penalized logistic regression to reduce overfitting.
Before fitting the classifier, all covariates are standardized using their training means and standard deviations.
The same transformation is applied to the corresponding holdout data.
The estimated trip-level collision probability is
\begin{equation*}
\widehat\pi_i=\sigma\!\left(\widehat\beta_0+\widehat{\boldsymbol\beta}_K^\top\mathbf K_i+\widehat{\boldsymbol\beta}_P^\top\mathbf P_i\right).
\end{equation*}
The corresponding binary prediction is
\[
{\widehat Y_i=\mathbf{1}\{\widehat\pi_i\geq\delta\},}
\]
where $\delta$ is the decision threshold selected using training data.

\section{Empirical Evaluation and Classification Challenges}
\label{sec:empirical-evaluation}

\par The trigger-selected dataset evaluates predictive performance and the incremental value of post-trip evidence; the claim-based dataset examines the sensitivity lost under a trigger requirement and the difficulty of identifying untriggered collisions.

\subsection{Datasets}
\label{sec:study-data}

\par We study two datasets from fleet vehicles.
The two datasets serve distinct roles in this study.
The first consists of trips selected by the data provider's upstream trigger detector.
Let $A_i^{\mathrm{long}}(t)$ and $A_i^{\mathrm{lat}}(t)$ denote longitudinal and lateral acceleration measured by an accelerometer at 100 Hz, respectively.
A trigger is generated when the combined acceleration magnitude, $\sqrt{(A_i^{\mathrm{long}}(t))^2+(A_i^{\mathrm{lat}}(t))^2}$, exceeds a threshold set by the data provider.
Once a trigger is generated, acceleration measurements within a short time interval around the trigger are retained at 100 Hz and transmitted to the cloud.
A recorded trigger does not necessarily indicate a collision.
The recorded triggers are manually reviewed by the data provider, and the resulting collision-positive or collision-negative labels are assigned to the corresponding trips, which we treat as ground truth.

\par The second dataset consists of reported claims provided by an insurer.
The reported time of loss is matched to the corresponding vehicle trip, and the resulting trip assignments are manually double-checked to establish collision-positive and collision-negative labels.

\par For both datasets, we use GPS speed, latitude, and longitude rather than the accelerometer measurements used to generate triggers.
These GPS measurements are originally sampled at 1 Hz.
Because the routine GPS records are compressed, explicitly stored observations are irregularly spaced on the one-second grid.
Before the reconstruction, the retained measurements cover only 13.3\% of the trip duration for speed and 12.8\% for GPS position (latitude and longitude).

\par To recover some of the omitted information, we apply a conservative reconstruction procedure on a one-second grid.
While the original selective recording algorithm considers 100 consecutive samples, our reconstruction is limited to gaps of at most 15 seconds, subject to speed and position consistency checks.
Speed is interpolated linearly, while latitude and longitude are reconstructed jointly along a geodesic path accounting for changes in speed.
This increases the mean coverage to 61.0\% for speed and 51.0\% for GPS position, and the remaining values are left missing.
Using speed as the magnitude of velocity and changes in GPS position as its direction, we derive longitudinal and lateral acceleration from differences between successive velocity vectors.
These quantities are calculated only when the required neighboring values are available.
The same procedure is applied to both datasets.
\begin{figure}[!t]
\centering
\includegraphics[width=\linewidth]{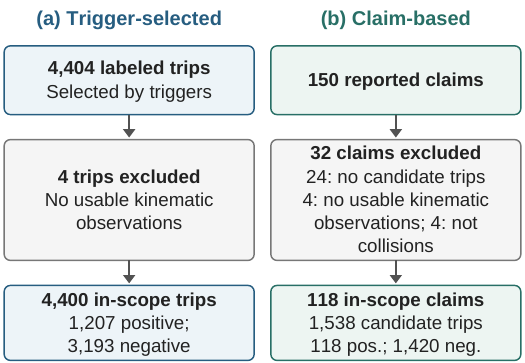}
\caption{Composition of the trigger-selected and claim-based study datasets.}
\label{fig:study-design}
\end{figure}

\par The trigger-selected dataset contains 4,404 labeled trips, as shown in the left panel of Fig.~\ref{fig:study-design}.
These trips were collected over the past two years.
Of the original 4,404 trips, four trips have no usable GPS-derived kinematic observations and are excluded, leaving 4,400 in-scope trips.
There are 1,207 collision-positive trips and 3,193 collision-negative trips.

\par The claim-based dataset contains 150 reported claims, as shown in the right panel of Fig.~\ref{fig:study-design}.
We exclude 24 claims with no candidate trips on the same accident date, four claims that have no usable GPS-derived kinematic observations, and four claims that are not collisions.
The remaining 118 in-scope claims contain 1,538 candidate trips.
Manual review identifies one collision-positive trip per claim; the other 1,420 are treated as collision-negative.
Of these candidate trips, 1,535 are eligible for evaluation (118 positive and 1,417 negative).

\par Both datasets are selected samples rather than representative samples of ordinary fleet operations.
Therefore, their collision proportions should not be interpreted as population collision rates.

\subsection{Trigger-Selected Data: Predictive Performance and Post-Trip Contribution}
\label{sec:internal-validation}

\par We use 30 randomized train--holdout splits, refitting the entire model on each training set.

\par In each repetition, trips are split approximately 80\%/20\% into training and holdout sets, keeping trips from the same driver--vehicle group together to prevent information leakage.
Within the training set, three-fold cross-validation is used to obtain out-of-fold kinematic evidence: each fold is scored using a local model trained without the trips in that fold.
The decision threshold is selected using training data to maximize precision subject to sensitivity of at least 0.80 and is then fixed for holdout evaluation.

\paragraph*{Predictive performance}
We denote true positives, false positives, true negatives, and false negatives by TP, FP, TN, and FN, respectively.
\begin{table*}[!t]
\centering
\caption{Predictive performance of the kinematics-only, post-trip-only, and proposed models across 30 holdouts.}
\label{tab:predictive-performance}
\footnotesize
\setlength{\tabcolsep}{2.2pt}
\renewcommand{\arraystretch}{1.15}
\begin{tabular*}{\linewidth}{@{\extracolsep{\fill}}lrrrrrrrrrr@{}}
\toprule
& \multicolumn{6}{c}{Performance (\%)} & \multicolumn{4}{c}{Confusion matrix (mean counts)} \\
\cmidrule(lr){2-7}\cmidrule(l){8-11}
Model & Sens. & Spec. & BA & Prec. & AP & AUROC & TP & FP & TN & FN \\
\midrule
\textbf{Proposed model} & \textbf{80.01} & \textbf{91.32} & \textbf{85.67} & \textbf{77.84} & \textbf{86.76} & \textbf{91.19} & \textbf{193.27} & \textbf{55.43} & \textbf{582.90} & \textbf{48.27} \\
Kinematics-only model & 79.67 & 87.48 & 83.58 & 70.78 & 83.96 & 89.95 & 192.43 & \textbf{79.90} & 558.43 & 49.10 \\
Post-trip-only model & 79.11 & 60.16 & 69.64 & 42.93 & 64.64 & 79.03 & 191.10 & 254.30 & 384.03 & 50.43 \\
\bottomrule
\end{tabular*}
\par\smallskip\raggedright\footnotesize
Sens.: sensitivity; Spec.: specificity; BA: balanced accuracy; Prec.: precision; AP: average precision; AUROC: area under the receiver operating characteristic curve. TP, FP, TN, and FN: true positives, false positives, true negatives, and false negatives, respectively.
\end{table*}

\par Table~\ref{tab:predictive-performance} compares all three models on the same 30 holdouts.
Balanced accuracy is the mean of sensitivity and specificity.
Average precision weights precision by each increment in recall.
AUROC measures how often a positive trip receives a higher score than a negative trip, with half credit for ties.

\par Using only kinematics derived from routine 1~Hz GPS records, the model achieves mean holdout sensitivity of 79.67\% and precision of 70.78\%.
Thus, this answers our first question: the model can identify collision trips without being given a suspected event time or a high-frequency accelerometer recording.

\par The proposed model achieves mean sensitivity, specificity, and precision of 80.01\%, 91.32\%, and 77.84\%, respectively.
Each holdout contains an average of 879.87 trips (241.53 positive and 638.33 negative).

\par The post-trip-only model achieves similar sensitivity but substantially lower specificity and precision than the kinematics-only model.
Its lower AP and AUROC also indicate weaker discrimination between collision-positive and collision-negative trips.
Adding kinematic evidence to the post-trip-only model reduces the mean number of false positives from 254.30 to 55.43 per holdout and increases precision from 42.93\% to 77.84\%, while sensitivity remains close to 80\%.

\paragraph*{Post-trip contribution}

\par Compared with the kinematics-only model, adding post-trip evidence reduces mean false positives from 79.90 to 55.43, increasing precision from 70.78\% to 77.84\% with little change in sensitivity (79.67\% versus 80.01\%).

\par To examine how post-trip evidence changes individual classifications, we compare the predictions of the kinematics-only and proposed models on the same holdout trips.
Table~\ref{tab:prediction-transitions} reports all eight possible classification transitions.
On average, 36.60 false positives are corrected to true negatives (FP$\to$TN), while 12.13 true negatives become false positives (TN$\to$FP), resulting in a net reduction of 24.47 false positives per holdout.
Among collision-positive trips, 7.47 previously missed collisions are recovered (FN$\to$TP), while 6.63 previously identified collisions are missed (TP$\to$FN).

\begin{table}[!t]
    \centering
    \caption{Mean trip counts across 30 holdouts.}
    \label{tab:prediction-transitions}
    \footnotesize
    \setlength{\tabcolsep}{3pt}
    \renewcommand{\arraystretch}{1.15}
    \resizebox{0.90\linewidth}{!}{%
        \begin{tabular*}{\linewidth}{@{\extracolsep{\fill}}lrlr@{}}
            \toprule
            \multicolumn{2}{c}{Non-collision trips} &
            \multicolumn{2}{c}{Collision trips} \\
            \cmidrule(r){1-2}\cmidrule(l){3-4}
            Outcome & Mean & Outcome & Mean \\
            \midrule
            $\mathrm{FP}\to\mathrm{TN}$ & 36.60  & $\mathrm{FN}\to\mathrm{TP}$ & 7.47   \\
            $\mathrm{TN}\to\mathrm{FP}$ & 12.13  & $\mathrm{TP}\to\mathrm{FN}$ & 6.63   \\
            $\mathrm{FP}\to\mathrm{FP}$ & 43.30  & $\mathrm{FN}\to\mathrm{FN}$ & 41.63  \\
            $\mathrm{TN}\to\mathrm{TN}$ & 546.30 & $\mathrm{TP}\to\mathrm{TP}$ & 185.80 \\
            \bottomrule
        \end{tabular*}%
    }
\end{table}

\begin{figure}[!t]
    \centering
    \includegraphics[width=0.85\linewidth]{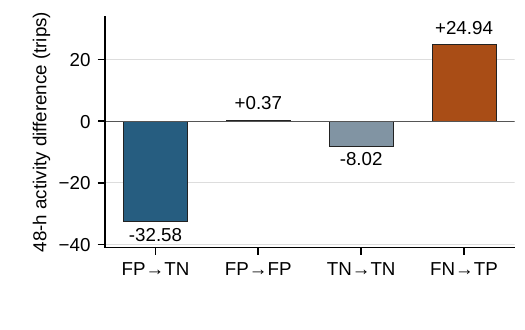}
    \caption{Mean 48-hour activity differences across 30 holdouts.}
    \label{fig:activity-differences}
\end{figure}

\par Fig.~\ref{fig:activity-differences} helps explain these classification changes.
We compare the expected and observed numbers of subsequent trips over 48 hours using the signed difference $E_i(48)-N_i(48)$.
For FP$\to$TN trips, the mean difference is $-32.58$, indicating substantially more subsequent driving than expected from the vehicle's historical usage.
In contrast, the mean difference is only $0.37$ for FP$\to$FP trips.
This suggests that continued vehicle activity can help distinguish collision-like driving patterns from actual collisions, allowing the classifier to reject some false alarms.
For FN$\to$TP trips, the mean difference is $24.94$, indicating less subsequent driving than expected.
Such reduced activity may provide additional evidence of a collision when the kinematic evidence alone is insufficient.

\subsection{Claim-Based Data: Lost Sensitivity and Classification Challenges}
\label{sec:claim-based-analysis}

\par We evaluate 1,535 eligible candidate trips from 118 claims using 30 claim-grouped train--holdout splits (94 training and 24 holdout claims).
The same model is fitted separately on each claim-based training set; each holdout contains 8 triggered and 16 untriggered collisions.

\par We classify each claim as triggered or untriggered according to whether its collision-positive trip has a recorded trigger.
All candidate trips belonging to a claim are assigned to the same group, regardless of their individual trigger status.

\par
\begin{figure}[!t]
    \centering
    \scalebox{1}[0.85]{%
        \includegraphics[width=0.92\linewidth]{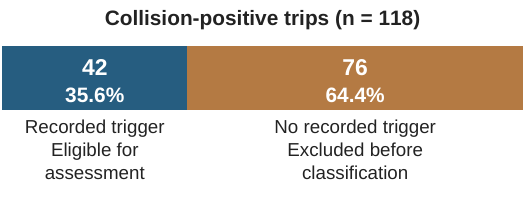}%
    }
    \caption{Coverage limit imposed by an upstream trigger requirement in the claim-based dataset.}
    \label{fig:trigger-coverage}
\end{figure}

 Of the 118 collision-positive trips, only 42 (35.6\%) have recorded triggers, imposing a 35.6\% upper bound on overall sensitivity for a trigger-required approach (Fig.~\ref{fig:trigger-coverage}).
This bound follows from observed trigger coverage, not a comparison with a particular competing detector.

\par By \eqref{eq:trigger-sensitivity}, overall holdout sensitivity includes contributions from both triggered and untriggered collisions; the latter is zero under a trigger requirement.

\par For each split, thresholds maximize training out-of-fold precision subject to sensitivity ranging floors from 80\% to 10\%; the same threshold is applied to both claim groups.
Table~\ref{tab:trigger-sensitivity} compares the proposed and kinematics-only models at the primary 80\% floor.
Table S2 of the Supplementary Material reports all floors and all-claim results.
Precision is averaged over holdouts with at least one predicted collision in the corresponding group.

\begin{table*}[!t]
\centering
\caption{Mean holdout performance by collision trigger status across 30 claim-based train--holdout splits (80\% sensitivity floor).}
\label{tab:trigger-sensitivity}
\footnotesize
\setlength{\tabcolsep}{1.6pt}
\renewcommand{\arraystretch}{1.02}
\begin{tabular*}{\linewidth}{@{\extracolsep{\fill}}ll*{10}{r}@{}}
\toprule
 & & \multicolumn{6}{c}{Performance (\%)} & \multicolumn{4}{c}{Confusion matrix (mean counts)}\\
\cmidrule(lr){3-8}\cmidrule(l){9-12}
\shortstack[l]{Sens.\\floor} & Claim group & Sens. & Spec. & BA & Prec. & AP & AUROC & TP & FP & TN & FN \\
\midrule
\multicolumn{12}{@{}l}{\textbf{Proposed model}}\\
80\% & Triggered & 94.58 & 47.30 & 70.94 & 18.59 & 64.68 & 87.81 & 7.57 & 35.03 & 33.10 & 0.43 \\
 & Untriggered & 71.04 & 54.46 & 62.75 & 11.19 & 24.39 & 69.39 & 11.37 & 95.13 & 116.57 & 4.63 \\
\midrule
\multicolumn{12}{@{}l}{\textbf{Kinematics-only model}}\\
80\% & Triggered & 93.75 & 50.79 & 72.27 & 20.11 & 63.43 & 88.12 & 7.50 & 32.73 & 35.40 & 0.50 \\
 & Untriggered & 72.71 & 48.46 & 60.59 & 10.38 & 24.13 & 67.64 & 11.63 & 108.70 & 103.00 & 4.37 \\
\bottomrule
\end{tabular*}
\par\smallskip\raggedright\footnotesize
Sens.: sensitivity; Spec.: specificity; BA: balanced accuracy; Prec.: precision; AP: average precision; AUROC: area under the receiver operating characteristic curve. TP, FP, TN, and FN: true positives, false positives, true negatives, and false negatives, respectively.
\end{table*}

\par At the primary 80\% training sensitivity floor, the combined model identified a mean of 11.37 of the 16 collisions with no recorded trigger per holdout (71.04\%).
All 16 would have been excluded from assessment under a trigger requirement.
Among the eight collisions with a recorded trigger, the model identified 7.57 on average (94.58\%).

\par Untriggered collisions remain more difficult to identify: sensitivity is lower at every floor (Table S2), including 71.04\% versus 94.58\% at the 80\% floor and 47.71\% versus 79.58\% at the 50\% floor.
AUROC is also lower for untriggered claims (69.39\% versus 87.81\%), so the difference is not limited to threshold choice.
Despite high sensitivity for triggered collisions, specificity and precision are substantially lower than in the trigger-selected analysis.
Precision is 18.59\% for triggered claims, 11.19\% for untriggered claims, and 13.17\% overall.

\par The lower proportion of collision-positive trips (27.43\% in the trigger-selected dataset versus a mean of 7.95\% in claim-based holdouts) partly explains the lower precision.
Holding the trigger-selected mean sensitivity and specificity fixed and applying each claim-based holdout's collision proportion yields a mean precision of 44.27\%, still above the observed 13.17\%.
Other possible explanations include the smaller positive training sample (at most 94 versus approximately 965), differences in severity, negative-trip selection, and kinematic data availability.
Overall specificity varies substantially across holdouts (SD: 14.51 percentage points); larger evaluation samples could improve stability, not necessarily precision.

\par Adding post-trip evidence reduces mean false positives from 141.43 to 130.17, with a slight decrease in sensitivity.
The reduction occurs in untriggered claims (specificity: 48.46\% to 54.46\%); triggered claims show no such improvement.

\par To examine why untriggered collisions are harder to identify, Table~\ref{tab:trigger-evidence} compares their kinematic evidence and subsequent vehicle activity with those of triggered collisions.

\begin{table}[!t]
\centering
\caption{Mean kinematic and post-trip evidence for collisions with and without recorded triggers.}
\label{tab:trigger-evidence}
\begingroup
\footnotesize
\setlength{\tabcolsep}{2pt}
\renewcommand{\arraystretch}{1.12}
\begin{tabular*}{\linewidth}{@{\extracolsep{\fill}}lrr@{}}
\toprule
Measure & \shortstack{Recorded\\trigger} & \shortstack{No recorded\\trigger} \\
\midrule
\multicolumn{3}{@{}l}{\textbf{Kinematic Evidence}} \\
\mbox{Pooled kinematic evidence score $\overline Z$} & $-1.657$ & $-3.068$ \\
\addlinespace[0.28em]
\multicolumn{3}{@{}l}{\textbf{Post-Trip Evidence}} \\
Observed trips, 48 h, $N(48)$ & 7.39 & 17.34 \\
Expected trips, 48 h, $E(48)$ & 16.17 & 17.23 \\
Activity deficit, $E(48)-N(48)$ & $+8.78$ & $-0.11$ \\
\bottomrule
\end{tabular*}
\endgroup
\end{table}

\par Untriggered collisions have a lower mean pooled score ($-3.068$ versus $-1.657$) and almost no mean 48-hour activity deficit ($-0.11$ trips versus $+8.78$ for triggered collisions), suggesting weaker evidence from both sources.

\par The weaker evidence among untriggered collisions may be related to collision severity.
Severity information is provided by the insurer and is available for 102 of the 118 claims.
As shown in Table~\ref{tab:collision-severity}, 80.3\% of the 71 severity-labeled collisions without recorded triggers are classified as minor.
This suggests that minor collisions are less likely to generate strong kinematic changes or substantial disruptions to subsequent vehicle activity, making them harder to distinguish from non-collision trips.

\begin{table}[!t]
\centering
\caption{Insurer-assigned collision severity by trigger status.}
\label{tab:collision-severity}
\footnotesize
\setlength{\tabcolsep}{5pt}
\renewcommand{\arraystretch}{1.13}
\begin{tabular*}{\linewidth}{@{\extracolsep{\fill}}lrrr@{}}
\toprule
Claim group & Minor & Moderate & Major\\
\midrule
Recorded trigger & 16 & 13 & 2 \\
No recorded trigger & 57 & 11 & 3 \\
\bottomrule
\end{tabular*}
\end{table}

\par Removing the trigger requirement addresses lost sensitivity, but the identification of untriggered, often minor collisions remains a challenge for the downstream classifier, particularly when controlling false positives.

\section{Interpretation of Kinematic Evidence}
\label{sec:kinematic-interpretation}

\par For retrospective review, identifying a likely collision trip still leaves the reviewer with a practical question: where in the trip should the review begin?
We therefore examine how closely the time of the strongest kinematic evidence agrees with the reference trigger time and use selected trajectories to illustrate the driving patterns that produce strong scores.

\subsection{Collision-Time Localization of Kinematic Evidence}
\label{sec:time-localization}

\par We use the same 30 fitted models and holdout trips as Section~\ref{sec:internal-validation}.
Recorded trigger timestamps serve only as reference times for evaluating localization, not as model inputs.

\par For a collision-positive trip, the estimated collision time is $\widehat t_i=t_i^\ast$, the maximizing center in \eqref{eq:max-pooling}.
Let $g_i$ denote the reference trigger time in seconds measured from the start of trip $i$.
Collision-negative trips are excluded from localization evaluation.

\begin{figure*}[!t]
    \centering
    \includegraphics[width=0.80\textwidth]{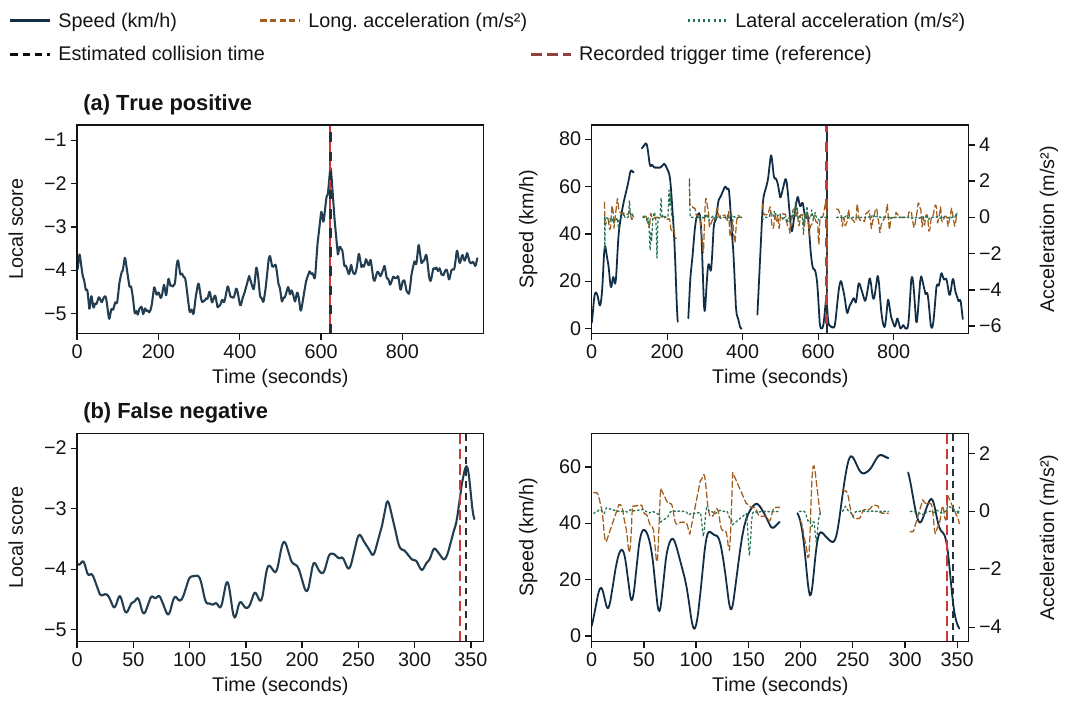}
    \caption{Local kinematic evidence scores (left) and observed kinematic signals (right) for a true-positive and a false-negative trip.}
    \label{fig:local-scores}
\end{figure*}

\par Fig.~\ref{fig:local-scores} compares a true-positive (TP) and a false-negative (FN) trip.
In the TP example, the evidence peaks near the reference time well before trip end.
In the FN example, the evidence also peaks near the reference time despite the negative trip-level classification.
Signal gaps reflect missing data from the data compression.
Fig.~S1 of the Supplementary Material provides all four examples.

\par
\begin{figure}[!t]
    \centering
    \includegraphics[width=0.85\linewidth]{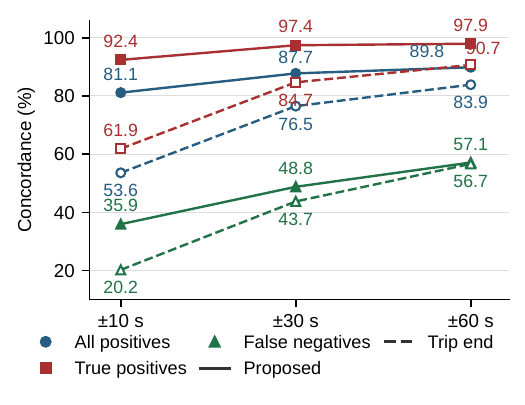}
    \caption{Collision-time concordance for the proposed estimate (solid lines) and the trip-end baseline (dashed lines).}
    \label{fig:localization-errors}
\end{figure}

 To evaluate localization, we compare the absolute differences from $g_i$ for the proposed estimate and trip end $L_i$:
\begin{equation*}
d_i^{\mathrm{prop}}=|\widehat t_i-g_i|,\qquad d_i^{\mathrm{end}}=|L_i-g_i|.
\end{equation*}
Table~\ref{tab:time-concordance} and Fig.~\ref{fig:localization-errors} report concordance within 10, 30, and 60 seconds, averaged across the same 30 holdouts for all positives, TPs, and FNs.

\begin{table}[!t]
    \centering
    \caption{Collision-time concordance (30-split means).}
    \label{tab:time-concordance}
    \footnotesize
    \setlength{\tabcolsep}{3pt}
    \renewcommand{\arraystretch}{1.15}
    \scalebox{1}{%
        \begin{tabular}{@{}llccc@{}}
            \toprule
            Population & Method & $\pm10$ s & $\pm30$ s & $\pm60$ s \\
            \midrule
            All positives & Proposed
                & \textbf{81.1\%} & \textbf{87.7\%} & \textbf{89.8\%} \\
                & Trip end & 53.6\% & 76.5\% & 83.9\% \\
            \addlinespace[4pt]
            True positives & Proposed
                & \textbf{92.4\%} & \textbf{97.4\%} & \textbf{97.9\%} \\
                & Trip end & 61.9\% & 84.7\% & 90.7\% \\
            \addlinespace[4pt]
            False negatives & Proposed
                & \textbf{35.9\%} & \textbf{48.8\%} & \textbf{57.1\%} \\
                & Trip end & 20.2\% & 43.7\% & 56.7\% \\
            \bottomrule
        \end{tabular}%
    }
\end{table}

\par The proposed estimate exceeds the trip-end baseline at all three tolerances for all three groups, especially within 10 seconds (gains of 27.5, 30.5, and 15.7 percentage points for all positives, TPs, and FNs).
The overall 60-second concordance is 89.8\% versus 83.9\% for trip end.
However, the corresponding concordance for TPs and FNs is 97.9\% and 57.1\%; in about 42.9\% of FNs the peak is more than one minute from the reference time.
Table~\ref{tab:tp-fn-evidence} also shows substantially weaker pooled evidence and larger mean absolute localization error for FNs, indicating that both the location and strength of evidence matter.

\begin{table}[!t]
\centering
\caption{Kinematic evidence and localization for TPs and FNs (30-split means).}
\label{tab:tp-fn-evidence}
\footnotesize
\begin{tabular*}{\linewidth}{@{\extracolsep{\fill}}lrr@{}}
\toprule
Measure & TP & FN\\
\midrule
Pooled kinematic evidence score $Z_i$ & 2.088 & $-2.383$\\
$Z_i$ percentile (all holdout trips) & 87.22 & 46.84\\
Mean absolute localization error (s) & 20.06 & 475.34\\
\bottomrule
\end{tabular*}
\end{table}

\par Improving localization for collisions with weaker kinematic evidence remains a direction for future research.

\subsection{Kinematic Features and Collision--Non-Collision Contrasts}
\label{sec:trajectory-contrasts}

\begin{figure}[!t]
    \centering
    \includegraphics[width=0.85\linewidth]{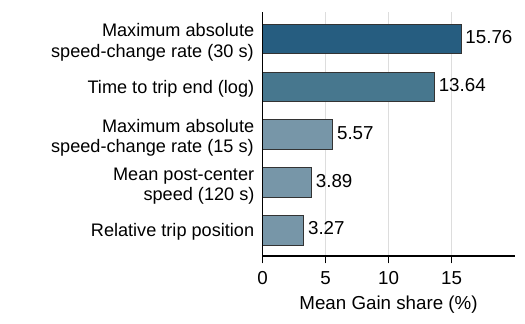}
    \caption{Top five kinematic features by mean share of total local XGBoost Gain across 30 train--holdout splits.}
    \label{fig:feature-importance}
\end{figure}

\paragraph*{Kinematic feature importance}
Fig.~\ref{fig:feature-importance} reports the five leading features by mean share of XGBoost Gain across 30 splits.
The 30-second maximum absolute speed-change rate (15.76\%) and log time to trip end (13.64\%) dominate, suggesting that abrupt changes and their location within a trip are particularly informative.

\begin{figure}[!t]
\centering
\includegraphics[width=\linewidth]{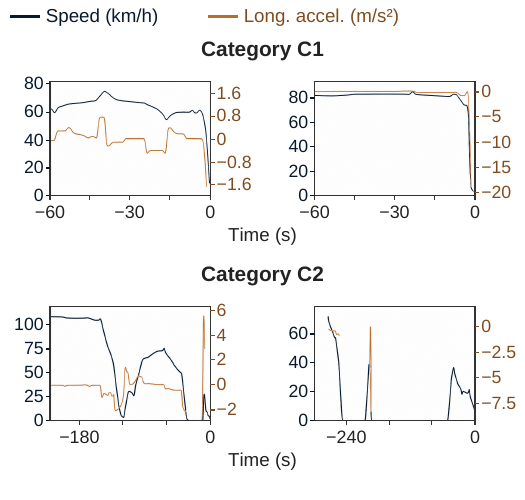}
\caption{Collision-positive examples: abrupt terminal deceleration (C1) and brief low-speed continuation after a disruption (C2). Two trips are shown per category. The darker trace is speed; the lighter trace is longitudinal acceleration.}
\label{fig:collision-trajectories}
\end{figure}

\begin{figure}[!t]
\centering
\includegraphics[width=\linewidth]{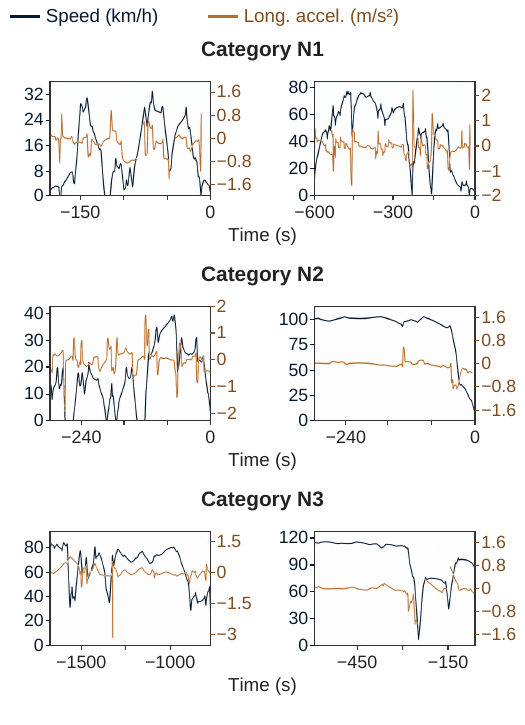}
\caption{Collision-negative contrasts: repeated slowing (N1), terminal speed reduction with mild deceleration (N2), and continued travel after an extreme maneuver (N3). Two selected trips are shown per category. The darker trace is speed; the lighter trace is longitudinal acceleration.}
\label{fig:noncollision-trajectories}
\end{figure}

\paragraph*{Illustrative kinematic contrasts}
Table~\ref{tab:trajectory-patterns} describes two collision-positive patterns (C1--C2) and three collision-negative patterns (N1--N3).
Figs.~\ref{fig:collision-trajectories} and~\ref{fig:noncollision-trajectories} show two selected examples per category; Figs.
S2--S3 provide all four. These are illustrative patterns, not model-discovered clusters.

\begin{table}[!t]
\centering
\caption{Representative kinematic patterns in collision-positive and collision-negative trips.}
\label{tab:trajectory-patterns}
\footnotesize
\renewcommand{\arraystretch}{1.15}
\setlength{\tabcolsep}{4pt}
\begin{tabular}{@{}p{.23\linewidth}p{.73\linewidth}@{}}
\toprule
Category & Characteristic trajectory\\
\midrule
\multicolumn{2}{@{}l@{}}{\textit{Collision-positive}}\\
C1 & Sharp speed drop with pronounced braking, followed by immediate trip termination.\\
C2 & A disruption followed by brief low-speed movement before trip termination.\\
\multicolumn{2}{@{}l@{}}{\textit{Collision-negative}}\\
N1 & Repeated braking and partial recovery, producing stepwise or zigzag slowing near trip end.\\
N2 & A large terminal speed reduction accompanied by comparatively mild braking.\\
N3 & Extreme maneuvers or abrupt speed changes followed by continued travel.\\
\bottomrule
\end{tabular}
\end{table}

\par Figs.~\ref{fig:collision-trajectories} and~\ref{fig:noncollision-trajectories} display speed and longitudinal acceleration for the selected examples.
Time is measured in seconds relative to trip end, with zero denoting the end of the trip.
C1, C2, N1, and N2 focus on the terminal portion; N3 instead highlights an earlier disruption and the subsequent driving.

\par Three contrasts illustrate the importance of temporal context. C1 shows abrupt terminal slowing, unlike the repeated braking and partial recovery in N1.
Large speed reductions in N2 are often accompanied by mild deceleration (around $2\,\mathrm{m}/\mathrm{s}^{2}$ or less), unlike C1. In C2, movement continues only briefly at low speed, possibly reflecting vehicle repositioning, whereas N3 shows continued travel after an abrupt maneuver.
Risky maneuvers can indicate driving risk \cite{chan2025assessing,Meng2022} without being confirmed collisions.
These examples illustrate why the intensity and timing of speed changes and subsequent movement matter for collision identification.

\section{Conclusion}
\label{sec:conclusion}

\par This paper proposed a retrospective trigger-blind framework to expand the set of assessable trips and identify collision-related evidence without requiring recorded triggers or collision-time annotations.
In the 4,400 trigger-selected trips, mean sensitivity, specificity, and precision were 80.01\%, 91.32\%, and 77.84\%. Post-trip evidence reduced false positives while recovering some missed collisions.
Across collision-positive holdouts, the estimated time fell within 60 seconds of the reference trigger time in 89.8\% of cases, exceeding the trip-end baseline.

\par In the claim-based dataset, 76 of 118 collisions lacked recorded triggers and would be excluded under a trigger requirement.
Under the primary 80\% training sensitivity floor, mean sensitivity was 94.58\% for triggered and 71.04\% for untriggered collisions; corresponding AUROC values were 87.81\% and 69.39\%.
Overall precision was 13.17\%. Untriggered collisions exhibited weaker kinematic evidence, less disruption of subsequent vehicle activity, and a higher proportion of minor collisions.
These findings support broader assessment while highlighting the need for improved downstream classification and false-positive control.

\par The proposed framework has two main limitations. 
First, since both datasets are selected samples, the reported performance may not generalize to the broader population of fleet operations.
Further validation using representative fleet data is needed to assess the framework's performance under real-world collision prevalence.
Second, the framework requires information observed after the trip.
The post-trip activity covariates require 48 hours of follow-up, although the gap until the next recorded trip may require a longer observation period.
The proposed framework is therefore intended for retrospective \textit{identification} rather than real-time \textit{detection}.

\par Future research will examine heterogeneity within collision-positive and collision-negative trips and address class imbalance.
Modeling distinct subclasses may help the downstream classifier capture weak collision evidence and improve both identification performance and interpretability.

\par Another direction for future research is network-level collision risk prediction.
By linking estimated collision times to available GPS positions, we aim to model collision risk jointly across interconnected intersections and road segments.
Such models could account for road geometry, spatial dependence across locations, and temporal dependence within and across days.
With appropriate measures of traffic exposure and accounting for uncertainty in collision labels, these models could predict which intersections are most susceptible to collisions at particular times of day and on particular days of the week.
This could support targeted road safety interventions and safer route planning.

\section*{Acknowledgment}

The authors thank the telematics data provider for providing access to the data and computing resources.
OpenAI's ChatGPT was used for language polishing throughout the manuscript and for revising the analysis and figure-formatting code.

\par The authors disclose financial support and access to data from the telematics data provider.
The authors declare no other competing interests.

\bibliographystyle{IEEEtran}
\bibliography{ref}

\begin{IEEEbiographynophoto}{Jongtaek Lee}
is a statistics Ph.D. student at the University of Toronto studying vehicle telematics and driving risk.
He is an Associate of the Society of Actuaries and Fellow of the Institute of Actuaries of Korea.
\end{IEEEbiographynophoto}

\begin{IEEEbiographynophoto}{Andrei L. Badescu}
is a professor at the University of Toronto researching stochastic modeling, statistical learning, and insurance telematics.
He is an Associate Editor of \textit{Insurance: Mathematics and Economics}, \textit{Annals of Actuarial Science}, and \textit{Risks}.
\end{IEEEbiographynophoto}

\begin{IEEEbiographynophoto}{X. Sheldon Lin}
is a professor at the University of Toronto researching statistical modeling and risk management.
He was Editor of \textit{Insurance: Mathematics and Economics} and Co-Editor of the \textit{North American Actuarial Journal}.
\end{IEEEbiographynophoto}

\end{document}